\documentclass[superscriptaddress,
 reprint,
 amssymb, amsmath,
 aip, cha 
]{revtex4-2}
\usepackage[utf8]{inputenc}
\usepackage[T1]{fontenc}
\usepackage{amsmath}
\usepackage{amsfonts}
\usepackage{amsthm}
\usepackage{amssymb}
\usepackage{graphicx}
\usepackage{bm}
\usepackage{grffile} 
\usepackage{dcolumn}
\usepackage{lipsum}
\usepackage{multirow}
\usepackage{tabularx}
\usepackage{booktabs}
\usepackage{tikz}
\usetikzlibrary{arrows.meta,calc,positioning,backgrounds}
\usepackage{pifont}
\definecolor{navy}{RGB}{31,64,88}
\definecolor{teal}{RGB}{33,115,120}
\definecolor{pale}{RGB}{233,244,244}
\definecolor{warm}{RGB}{169,91,40}
\definecolor{lightwarm}{RGB}{252,242,232}
\definecolor{ink}{RGB}{42,49,56}

\usepackage{url}
\usepackage{listings}
\newtheorem{theorem}{Theorem}[section]

\theoremstyle{remark}
\newtheorem{remark}[theorem]{Remark}

\usepackage{enumitem}

\newcommand*{\R}{{\mathbb{R}}}

\newcommand*{\dt}{\Delta t}
\newcommand{\diag}{\operatorname{diag}}
\newcommand{\norm}[1]{\lVert#1\rVert}

\graphicspath{{}}

\begin{document}


\title{From residual LSTMs to continuous-time dynamics with memory}

\author{Georg~A. Gottwald}
 \email{georg.gottwald@sydney.edu.au}
 \affiliation{\mbox{School of Mathematics and Statistics, The University of Sydney, Sydney, NSW 2006, Australia}}

\date{\today}


\begin{abstract}
We derive a continuous-time limit of a long short-term memory network (LSTM) with a residual connection in its hidden-state update. A logarithmic scaling of the forget- and input-gate biases, together with an explicit step size in the residual update, renders the residual LSTM a first-order convergent discretisation of coupled ordinary differential equations for the hidden and cell states. Eliminating the cell states of a residual LSTM by variation of constants produces an exact nonlinear memory equation of Volterra type for the hidden state, whereas the standard LSTM yields Markovian hidden-state dynamics in the same limit. This establishes a structural relationship between the architecture of an LSTM and its induced memory operator. Near equilibrium, the memory kernel can be written as a finite sum of exponentials, of the form arising from a linear Mori--Zwanzig reduction, and each hidden variable receives its memory through a single relaxation rate set by its forget gate. The memory arises from a projection of a finite-dimensional Markovian system; we characterise the type of kernels this allows and distinguish them from intrinsically infinite-dimensional memory. For the particular purpose of learning the one-step map of a dynamical system, our continuous-time limit suggests a particular type of transfer learning: a trained surrogate map can be transferred between sampling intervals by a well-defined rescaling of its gate biases and residual step. We corroborate our findings with numerical simulations for the chaotic Lorenz 1963 system. Moreover, we show that a network trained on partial observations of a system with an exponential Mori--Zwanzig memory kernel learns memory dynamics close to those of the underlying dynamical system.
\end{abstract}

\maketitle


\begin{quotation}
Recurrent neural networks such as long short-term memory networks (LSTM) are widely used to learn dynamical systems from time series, particularly when the observed variables depend on their own past; for example, when partial observations are available. Yet it is an open question what kind of memory a given architecture can represent. We address this question by viewing LSTMs as discretisations of continuous-time dynamics. When a residual connection is added to the hidden-state update and the gate biases are rescaled logarithmically with the sampling interval, the network converges to coupled differential equations for its hidden and its memory-cell variables. Eliminating the memory cells exactly yields an evolution equation for the hidden state that depends on its entire past. Near equilibrium this memory is an exponentially decaying kernel, of the kind found in Mori--Zwanzig and generalised Langevin descriptions, with decay rates set directly by the forget gates. Without the residual connection no such memory arises in this limit. The result makes explicit which memory kernels an LSTM can represent and how their timescales are encoded in its parameters. The continuous-time description has practical implications: a network trained on data sampled at one rate can forecast data sampled at another after a simple rescaling, and a network trained on partial observations of a chaotic system learns a memory close to that of its hidden dynamics.
\end{quotation}


\section{Introduction}

Long short-term memory networks (LSTMs) form a particular class of recurrent neural networks, designed to capture long-term dependencies~\cite{HochreiterSchmidhuber97,GersEtAl00}. They have been used extensively in learning dynamical systems from time series and building surrogate maps to simulate complex dynamical systems, see for example~\cite{VlachasEtAl18}. In recent years, however, simpler architectures such as random feature models and reservoir computers have often been found to achieve comparable or better forecasting skill for dynamical systems at a fraction of the computational cost~\cite{MaGo25,SchoeWhEtAl26}. Nevertheless, the LSTM architecture constitutes a valuable and powerful framework, especially for systems with memory and for partially observed systems, and was shown to recover non-Markovian dynamics and closure terms in complex dynamical systems~\cite{MaulikEtAl20,WangEtAl20,HarlimEtAl21}. Going beyond the application to learning dynamical systems, LSTMs have been shown to achieve favourable performance when scaled up to compete with modern LLMs and transformers~\cite{BeckEtAl24}. 

Previous studies have exploited the memory mechanism intrinsic to LSTMs to approximate non-Markovian closure terms, as described by the Mori--Zwanzig formalism~\cite{MaEtAl19,MaulikEtAl20,WangEtAl20,HarlimEtAl21,VenturiLi23}. Here we investigate the converse question: what memory equation is intrinsically represented by the dynamics of an LSTM? Leveraging ideas from numerical analysis, it has been recognised that the continuum limit of deep neural networks provides a useful framework in which to understand properties of neural networks such as their stability~\cite{HaberRuthotto17,E17}. The depth is viewed as a time variable and the vector field quantifies the change of the output variables as they vary across the depth of the neural network in the limit of infinite depth. This has led to the concept of neural ordinary differential equations, or neural ODEs~\cite{ChenEtAl18}, which allows one to apply techniques and insights from dynamical systems theory to enlarge our understanding of neural network architectures. The continuum view has also led to a better understanding of the observation that skip connections improve the performance and stability of deep neural networks, mitigating the problem of vanishing gradients~\cite{HeEtAl16,E17}. 

For LSTMs the natural continuum variable is physical time rather than network depth: we consider input data sampled ever more finely from a signal that is continuous in time. Such continuous-time interpretations of recurrent neural networks have previously been investigated from several perspectives~\cite{MeiEisner17,DeBrouwerEtAl19,RubanovaEtAl19,LechnerHasani20}. \citet{TallecOllivier18} showed that gating mechanisms can be motivated by invariance under time transformations, relating the gate values to characteristic relaxation times. \citet{LechnerHasani20} introduced ODE-LSTMs, in which a continuously evolving hidden state is combined with discrete LSTM memory updates to accommodate irregularly sampled observations; this will motivate the bias scaling we employ below. Recurrent architectures whose hidden-state update is an explicit Euler step with a prescribed step size, such as the AntisymmetricRNN~\cite{ChangEtAl19}, the Lipschitz RNN~\cite{ErichsonEtAl21} and the coupled oscillatory RNN~\cite{RuschMishra21}, have been designed from discretised differential equations to control the stability of gradients. In the context of state-space models it has been observed that a sigmoidal gate can be interpreted as the discretisation of a linear relaxation equation, with a step size determined by the gate pre-activation~\cite{GuEtAl21,GuDao23}. In a complementary direction, \citet{VenturiLi23} developed a general Mori--Zwanzig formulation of neural-network dynamics using projection operators, deriving exact memory equations for reduced network observables. 

Here we propose a modification of the LSTM, introducing a residual (skip) connection in the hidden-state update, and establish a controlled continuum limit in which both the hidden and cell states evolve continuously. The resulting equations allow the cell variables to be eliminated explicitly, yielding a nonlinear memory equation of Volterra type for the hidden state. Its linearisation provides a memory kernel whose relaxation rates and coupling coefficients are determined directly by the network parameters. In certain cases the derived continuum equation with memory can be viewed as a generalised Langevin equation and hence as the result of a Mori--Zwanzig projection onto the resolved variables~\cite{Zwanzig,GivonEtAl04,GottwaldEtAl17}. 

The continuous-time limit points to two different practical consequences for the application of LSTMs to learning dynamical systems: First, the continuous-time description allows us to characterise what type of memory kernels the LSTM architecture is able to represent, and hence sets out the class of dynamical systems amenable to LSTMs. We provide numerical simulations that suggest that the memory kernel of the LSTM resembles the one of the dynamical system it has been trained on. Second, the continuous-time description identifies how to perform transfer learning when the learned network is used for forecasting with a time step different to the sampling time used for training, avoiding "inverse crimes" which often cause numerical instabilities~\cite{KrishnapriyanEtAl23}. We illustrate this in numerical simulations on the chaotic Lorenz 1963 system.

The paper is organised as follows. In Section~\ref{sec:LSTM} we review the LSTM architecture and introduce our skip connection. In Section~\ref{sec:cntlim} we perform a continuum limit for both, the standard and our modified LSTM architectures and show how in the case of skip connections the hidden variables are governed by a non-Markovian evolution equation. In Section~\ref{sec:lin} we establish that the linearised dynamics can be viewed as a Mori--Zwanzig projection, leading to a generalised Langevin equation, and in Section~\ref{sec:kernels} we characterise the memory kernels the architecture can represent. Section~\ref{sec:num} provides a numerical illustration of our results. We show that transfer learning is possible between sampling intervals and perform a comparison between the memory kernel of the LSTM and that of the underlying dynamical system. We conclude in Section~\ref{sec:disc} with a discussion and an outlook. 


\section{Long short-term memory networks}
\label{sec:LSTM}
\begin{figure*}[htbp]
\centering
\resizebox{\textwidth}{!}{%
\begin{tikzpicture}[>=Latex, every node/.style={font=\small},
gate/.style={draw=teal,fill=pale,rounded corners=3pt,minimum width=1.25cm,minimum height=0.62cm,align=center,line width=0.9pt},
operation/.style={circle,draw=navy,fill=white,minimum size=0.62cm,inner sep=0pt,line width=0.9pt},
mathnode/.style={font=\small},
wire/.style={-{Latex[length=2.4mm]},line width=0.95pt,draw=navy},
skipwire/.style={-{Latex[length=2.5mm]},line width=1.35pt,draw=warm}]
\node[mathnode] (cin) at (0.1,4.4) {$c_n$};
\node[operation] (fmul) at (3.2,4.4) {$\times$};
\node[operation] (igmul) at (6.45,3.65) {$\times$};
\node[operation] (cadd) at (8.8,4.4) {$+$};
\node[mathnode] (cout) at (10.05,4.4) {$c_{n+1}$};
\draw[wire] (cin) -- (fmul);
\draw[wire] (fmul) -- (cadd);
\draw[wire] (igmul) -- (cadd.south west);
\draw[wire] (cadd) -- (cout);
\node[gate] (fgate) at (3.2,2.65) {$f_n$};
\node[gate] (igate) at (5.55,2.65) {$i_n$};
\node[gate] (ggate) at (7.25,2.65) {$\tilde{c}_n$};
\node[gate] (ogate) at (9.35,1.65) {$o_n$};
\draw[wire] (fgate) -- (fmul);
\draw[wire] (igate) -- (igmul);
\draw[wire] (ggate) -- (igmul);
\node[mathnode,anchor=east] (input) at (1.0,0.65) {$(x_n,h_n)$};
\coordinate (feed) at (1.35,0.65);
\draw[wire] (input.east) -- (feed);
\draw[draw=navy,line width=0.95pt] (feed) -- (9.35,0.65);
\foreach \xx in {3.2,5.55,7.25} {
  \draw[wire] (\xx,0.65) -- (\xx,2.29);
  \fill[navy] (\xx,0.65) circle (1.4pt);
}
\draw[wire] (9.35,0.65) -- (ogate);
\node[gate,minimum width=1.30cm,fill=white] (tanhc) at (10.7,2.75) {$\tanh$};
\draw[wire] (cout.east) -- (10.7,4.4) -- (tanhc);
\node[operation] (omul) at (12.15,2.75) {$\times$};
\draw[wire] (tanhc) -- (omul);
\draw[wire] (ogate.east) -- (12.15,1.65) -- (omul);
\node[gate,minimum width=0.84cm,fill=lightwarm,draw=warm] (step) at (13.35,2.75) {$\dt$};
\draw[wire] (omul) -- (step);
\node[operation,draw=warm] (hadd) at (14.50,2.75) {$+$};
\draw[wire] (step) -- (hadd);
\node[mathnode,anchor=west] (hout) at (15.25,2.75) {$h_{n+1}$};
\draw[wire] (hadd) -- (hout);
\node[mathnode,anchor=west,text=warm] (hin) at (0.25,-0.50) {$h_n$};
\draw[skipwire] (hin.east) -- (1.45,-0.50) -- (14.50,-0.50) -- (hadd.south);
\node[text=warm,font=\small\bfseries,fill=white,inner sep=2pt] at (10.7,-0.50) {residual hidden-state skip};
\end{tikzpicture}}
\caption{Schematic of an LSTM cell with the proposed residual modification of its hidden-state update. The blue-grey branches implement $c_{n+1}=f_n\odot c_n+i_n\odot \tilde{c}_n$ and $o_n\odot\tanh(c_{n+1})$; the orange branch adds the skip connection $h_n$ and an explicit time step $\dt$. Removing the orange elements recovers the standard LSTM~\eqref{eq:hn_standard}. The gates $f_n$, $i_n$, $o_n$ and the candidate $\tilde{c}_n$ are functions of $(x_n,h_n)$; a single box denotes the corresponding componentwise vector. Circled multiplication signs denote componentwise multiplication~$\odot$.}
\label{fig:LSTM}
\end{figure*}
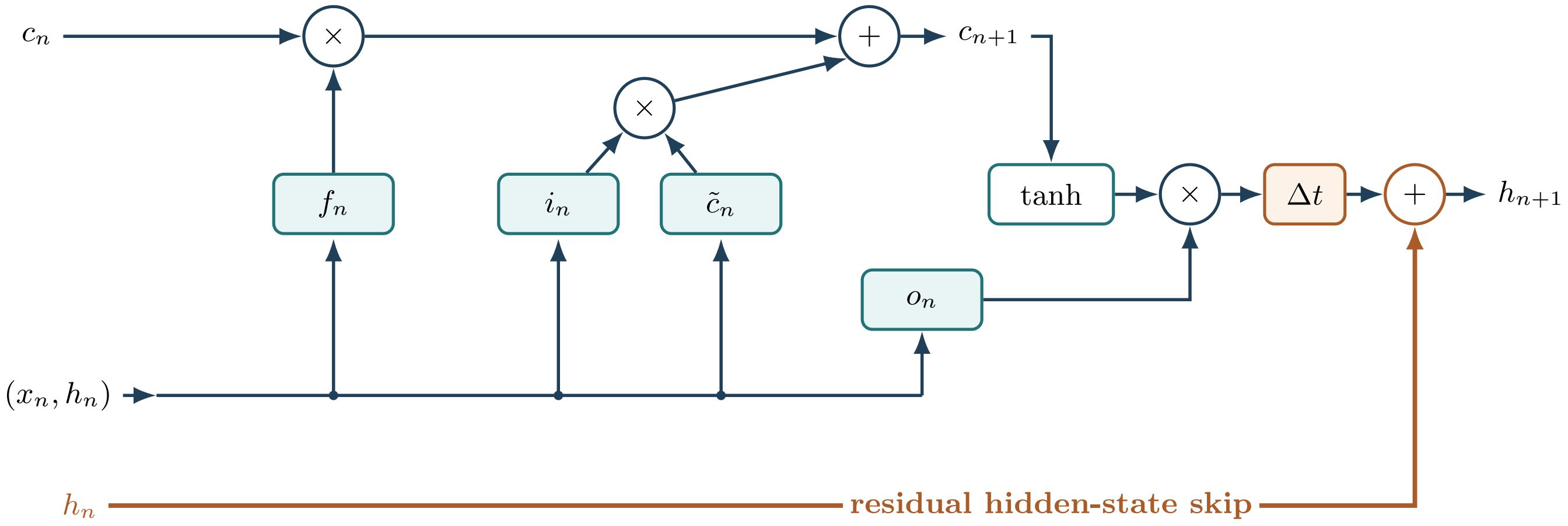

In LSTM architectures~\cite{HochreiterSchmidhuber97,GersEtAl00}, depicted in Figure~\ref{fig:LSTM}, the input $x_n\in \R^d$ generates an output $y_n\in \R^{d_y}$, which is given as an affine linear transformation of the hidden state $h_n \in \R^m$ as $y_n=W_y h_n+b_y$ with unknown $W_y\in \R^{d_y\times m}$ and bias $b_y\in \R^{d_y}$ to be learned. The input data $x_n$ is provided, for example, by a time series sampled at times $t_n=n \dt$. A frequent application in dynamical systems is to learn the one-step propagator map $y_n=x_{n+1}$ from past data $x_n$. In a standard LSTM the hidden states evolve according to
\begin{align}
\label{eq:hn_standard}
h_{n+1}=o_n\odot\tanh(c_{n+1}),
\end{align}
which is driven by a cell state $c_n$ and an output gate  
\begin{align}
o_n=\sigma(W_o x_n+U_o h_n+b_o),
\end{align}
where the activation function $\sigma$ acts componentwise and $\odot$ denotes componentwise multiplication. The cell state $c_n$ has its own evolution,
\begin{align}
c_{n+1}=f_n\odot c_n+i_n\odot \tilde{c}_n
\label{eq:cn}
\end{align}
driven by forget gates $f_n$ and input gates $i_n$,
\begin{align}
f_n&=\sigma(W_f x_n+U_f h_n+b_f), \nonumber \\ 
i_n&=\sigma(W_i x_n+U_i h_n+b_i),
\label{eq:gates}
\end{align}
and by the candidate cell state
\begin{align}
\tilde{c}_n&=\tanh(W_{\tilde{c}} x_n+U_{\tilde{c}} h_n+b_{\tilde{c}}),
\label{eq:cand}
\end{align}
The input gate $i_n$  controls how much of the candidate state $\tilde{c}_n$ is accepted by the cell state, and the forget gate $f_n$ controls how much of the previous cell state $c_n$ is retained, thereby selecting relevant features and filtering out less useful ones. The forget gate will be the source of all memory timescales below. As usual, $\sigma(z)=(1+e^{-z})^{-1}$ denotes the logistic sigmoidal activation function. The cell update~\eqref{eq:cn} accumulates gated inputs, whereas the standard hidden state is an algebraic output of the cell state. We modify this standard LSTM architecture by augmenting the standard hidden-state update~\eqref{eq:hn_standard} by a residual (skip) connection with 
\begin{align}
h_{n+1}=h_n+\dt\,o_n\odot\tanh(c_{n+1}).
\label{eq:hn_skip}
\end{align}
The hidden-state update~\eqref{eq:hn_skip} is akin to skip connections in recurrent neural networks~\cite{WangTian16} and resembles a forward-Euler step for an ordinary differential equation~\cite{ChangEtAl19}, here of the form $\dot h = o(t)\odot\tanh(c(t))$. We will choose below a scaling with $\dt$ to construct a continuum limit as $\dt\to0$. 

Defining $D_n=\diag(f_n)$ and $u_n=i_n\odot \tilde{c}_n$, the discrete cell state update~\eqref{eq:cn} can be iterated to yield 
\begin{align}
c_n=\Big(\prod_{j=0}^{n-1}D_j\Big)c_0 +\sum_{k=0}^{n-1}\Big(\prod_{j=k+1}^{n-1}D_j\Big)u_k,
\label{eq:discrete-memory}
\end{align}
with the convention that an empty product is the identity. This reveals how the cell state involves memory by storing a weighted history. In the following we will show that for the hidden-state update~\eqref{eq:hn_skip} the cell state's memory further induces nontrivial memory in the hidden state. 

%


\section{Continuum limit}
\label{sec:cntlim}
We consider the case of a discretely sampled continuous-time dynamical system with increasing sampling frequency. Fix $T>0$ and a time step $\dt=T/N$, and let $x_n=x(t_n)$ with $t_n=n\dt$. We allow the forget- and input-gate biases $b_f$ and $b_i$ to depend on $\dt$ according to
\begin{align}
b_f^{(\dt)}&=b_f-\log(\dt)\bm 1, \nonumber \\
b_i^{(\dt)}&=b_i+\log(\dt)\bm 1.
\label{eq:bias}
\end{align}
All other weight matrices $W_{f,i,o,\tilde{c}}$ and $U_{f,i,o,\tilde{c}}$ as well as the biases $b_o$ and $b_{\tilde{c}}$ are kept independent of the sampling time $\dt$. Here $\bm 1=(1,\dots,1)^\top\in\R^m$, and $\dt$ is understood as dimensionless, after choosing a reference time unit. Our scaling is closely related to the chrono initialisation of LSTMs~\cite{TallecOllivier18}, in which $b_f=\log T_c$ and $b_i=-b_f$, where $T_c$ is a randomly drawn characteristic memory time measured in time steps. The scaling~\eqref{eq:bias} has exactly this form with $T_c=\tau/\dt$ for the physical time $\tau=e^{b_f}$. 
This suggests an interpretation of forget gates as controlling characteristic relaxation times~\cite{TallecOllivier18}. Indeed, as we shall see below, the scaling in~\eqref{eq:bias} leads to a finite physical relaxation time $\tau_j=1/\lambda_j$ for each memory cell in the continuum limit. For a constant decay rate $\lambda_j$, the corresponding number of discrete time steps over which information is retained scales as $N_{\lambda_j}\sim 1/\lambda_j\dt$. In particular, representing a memory kernel of an underlying dynamical system with a characteristic exponential decay rate $\mu$ requires a memory cell with $\lambda_j\approx\mu$, corresponding to a memory duration of order $1/(\mu\dt)$ discrete time steps. The logarithmic scaling thus permits fixed physical memory timescales to be maintained as the sampling interval tends to zero. 
The output and candidate gates remain independent of $\dt$. Defining the affine linear transformations of the respective gates as
\begin{align}
F(h,x)&=W_fx+U_fh+b_f, \nonumber\\
I(h,x)&=W_ix+U_ih+b_i, \nonumber \\
O(h,x)&=W_ox+U_oh+b_o, \nonumber \\
\tilde{C}(h,x)&=W_{\tilde{c}}x+U_{\tilde{c}}h+b_{\tilde{c}},
\end{align}
we express the respective gates as
\begin{align}\label{eq:exact-scaled}
f^{(\dt)}(h,x)&=\frac{1}{\bm1+\dt\, e^{-F(h,x)}} = \bm1-\dt\, e^{-F}+\mathcal{O}(\dt^2),\\
i^{(\dt)}(h,x)&=\frac{\dt\, e^{I(h,x)}}{\bm1+\dt\, e^{I(h,x)}} = \dt\, e^{I}+\mathcal{O}(\dt^2),\label{eq:exact-scaled-i}
\end{align}
where again all exponentials and quotients are evaluated componentwise. 
Now consider continuously sampled data $x(t)$ by letting $\dt \to 0$. This allows for a continuum limit of LSTMs. Define the $m$-dimensional vector-valued functions 
\begin{align}
\lambda(h,x)&=e^{-F(h,x)}, \nonumber \\
q(h,x)&=e^{I(h,x)}\odot\tanh(\tilde{C}(h,x)),
\label{eq:def_lq}
\end{align}
with $\lambda_j>0$ for $j=1,\dots,m$. For the standard LSTM without skip connection, the hidden-state update~\eqref{eq:hn_standard} is not small in $\dt$: it is one iteration of the map $h\mapsto\sigma(O(h,x))\odot\tanh(c)$ at frozen $(c,x)$. This map always has a fixed point, since it maps $\R^m$ into the box $(-1,1)^m$. A continuum limit exists if this fixed point is unique and attracting, uniformly in $(c,x)$. A sufficient condition for this is that the map is a contraction, which holds if $\norm{U_o}_\infty<4$, since $0<\sigma'\le 1/4$ and $|\tanh|<1$. In that case the discrete LSTM updates~\eqref{eq:cn} and~\eqref{eq:hn_standard} reduce to a single ODE for the cell state augmented by an algebraic implicit equation determining the hidden state with
\begin{align}
\dot c&=-\lambda(h,x(t))\odot c+q(h,x(t)),
\label{eq:limiting-ode_standard_c}
\\
h&=a(h,x(t))\odot\tanh(c),
\label{eq:limiting-ode_standard_h}
\end{align}
where for ease of notation we introduced the $m$-dimensional vector-valued function
\begin{align}
a(h,x)&=\sigma(O(h,x)),
\label{eq:def_a}
\end{align}
with $0<a_j<1$ for all $j=1,\dots,m$. (See Remark~\ref{rem:standard} in Appendix~\ref{a.cntlimthrm} for the convergence of the discrete updates and the initialisation of the hidden state). 

For the modified LSTM with a skip connection the discrete updates~\eqref{eq:cn} and~\eqref{eq:hn_skip} converge to a set of two coupled ODEs for the cell state $c(t)$ and the hidden state $h(t)$,
\begin{align}
\dot c&=-\lambda(h,x(t))\odot c+q(h,x(t)),
\label{eq:limiting-ode_skip_c} \\
\dot h&=a(h,x(t))\odot\tanh(c).
\label{eq:limiting-ode_skip_h}
\end{align}


Theorem~\ref{thm:limit} in Appendix~\ref{a.cntlimthrm} formalises the above derivation and shows that the residual LSTM is a first-order convergent discretisation of~\eqref{eq:limiting-ode_skip_c}--\eqref{eq:limiting-ode_skip_h}, uniformly on $[0,T]$. Note that in both formulations of the LSTM the cell state $c(t)$ evolves according to the same evolution equation. Our aim is now to find an explicit equation for the hidden state $h(t)$. We do so by employing variation of constants (Duhamel's formula), the finite-dimensional analogue of the Dyson identity underlying the Mori--Zwanzig formalism~\cite{Zwanzig}, and solve explicitly for the cell state conditioned on the hidden variable. The continuous-time cell equation~\eqref{eq:limiting-ode_standard_c} (or~\eqref{eq:limiting-ode_skip_c}) is diagonal and linear in $c$ conditional on the trajectory of the hidden state $h$. Define the propagator
\begin{align}
\mathcal U(t,s;h)=\diag\left(\exp\left[-\int_s^t\lambda_j(h(r),x(r))\,dr\right]\right)
\label{eq:propagator}
\end{align}
for $0\le s\le t\le T$, where we suppress the dependence on $x$. Then the solution of the cell state equation~\eqref{eq:limiting-ode_standard_c} (or~\eqref{eq:limiting-ode_skip_c}) can be written as
\begin{align}
c(t)=\mathcal U(t,0;h)c_0 +\int_0^t\mathcal U(t,s;h)q(h(s),x(s))\,ds.
\label{eq:variation}
\end{align}
Note that the cell state at time $t$ depends on the whole past trajectory $\{h(s)\colon 0\le s\le t\}$ of the hidden state. This is the continuous-time analogue of the memory present in the cell state of the discrete formulation~\eqref{eq:discrete-memory}. 

We now ask how this memory manifests itself in the hidden state $h(t)$. Let us first consider the standard LSTM with the continuum limit~\eqref{eq:limiting-ode_standard_c}--\eqref{eq:limiting-ode_standard_h}. Since $|h_j|<a_j$ and the $\tanh$-function is invertible, the algebraic relationship $h=a(h,x)\odot\tanh(c)$ can be solved to yield $c=\operatorname{artanh}\big(h\oslash a(h,x)\big)$, where $\oslash$ denotes componentwise division. Under the contraction condition $\norm{U_o}_\infty<4$ stated above, the map $c\mapsto h$ defined by~\eqref{eq:limiting-ode_standard_h} is a diffeomorphism for fixed $x$. Using the chain rule in the cell state equation~\eqref{eq:limiting-ode_standard_c} we obtain a non-autonomous first-order ODE for the hidden variable $h$, which involves $x$ and $\dot x$. Thus, under these assumptions, the standard LSTM does not exhibit genuinely non-Markovian dynamics when the full hidden state is retained. 

On the contrary, the modified LSTM with a skip connection and its associated continuum limit~\eqref{eq:limiting-ode_skip_c}--\eqref{eq:limiting-ode_skip_h} leads to a nonlinear memory equation of Volterra type for the hidden state,
\begin{align}
\dot h=a(h,x(t))\odot &\tanh\Bigg(\mathcal U(t,0;h)c_0 \nonumber\\ 
&+\int_0^t\mathcal U(t,s;h)q(h(s),x(s))\,ds\Bigg),
\label{eq:volterra}
\end{align}
as can be seen by inserting $c$ defined by \eqref{eq:variation} into \eqref{eq:limiting-ode_skip_h}. Conversely, a sufficiently regular solution of \eqref{eq:volterra}, with $c$ defined by \eqref{eq:variation}, solves \eqref{eq:limiting-ode_skip_c}--\eqref{eq:limiting-ode_skip_h}, as can be seen by differentiating \eqref{eq:variation} to recover the cell equation and the specified initial condition. Strictly speaking, \eqref{eq:volterra} is a functional differential equation, since the propagator $\mathcal U(t,s;h)$ depends on the whole path $\{h(r)\colon s\le r\le t\}$ and not only on $h(s)$.

Note that the hidden state does not obey any Markovian first-order ODE of the form $\dot h = G(h,t)$: for a fixed initial condition $h(0)=h_0$ and given input $x$, the initial time-derivative $\dot h(0)=a(h_0,x(0))\odot\tanh(c_0)$ differs for different unresolved cell states $c_0=c(0)$. Of course, the evolution of the full state $(h,c)$ is Markovian. In fact, the memory of the hidden state is of a particularly simple kind. Since $a_j>0$, \eqref{eq:limiting-ode_skip_h} can be inverted along solutions, $c=\operatorname{artanh}(v)$ with $v=\dot h\oslash a(h,x)$, and inserting this into~\eqref{eq:limiting-ode_skip_c} yields the closed second-order ODE
\begin{align}
\ddot h = a\odot(\bm 1-v\odot v)\odot\big(q-\lambda\odot\operatorname{artanh}(v)\big)+\dot h\odot\dot a\oslash a,
\label{eq:second-order}
\end{align}
where $a$, $\lambda$ and $q$ are evaluated at $(h(t),x(t))$, and $\dot a=\sigma'(O(h,x))\odot(U_o\dot h+W_o\dot x)$. The residual LSTM is therefore equivalent to an inertial, second-order system for $h$, in which the cell state plays the role of a nonlinear momentum, the decay rate $\lambda$ that of a friction coefficient, $q$ that of a force, and $a$ imposes a componentwise limit on the velocity with $|\dot h_j|<a_j$. The hidden state is hence non-Markovian in the same sense in which the evolution of the position of a particle is non-Markovian when viewed in isolation from its velocity. The same holds at the discrete level, where $c_{n}$ can be recovered from $h_{n}$ and $h_{n-1}$ via~\eqref{eq:hn_skip}. Note that we performed an exact coordinate elimination of $c$ via variation of constants, rather than employing a conditional-expectation Mori--Zwanzig projection. The non-Markovian formulation~\eqref{eq:volterra} nevertheless exposes the memory timescales $1/\lambda_j$ explicitly and is the natural starting point for a comparison with Mori--Zwanzig reductions. 
However, the memory term in~\eqref{eq:volterra} is in general not a convolution of a fixed kernel $K(t-s)$ against $h(s)$. Its input $q(h(s),x(s))$ passes through a trajectory-dependent propagator and an outer function evaluation by $\tanh$. 
However, the memory term can be expressed as an ordinary convolution kernel, as found in Mori--Zwanzig projections, after linearisation around a constant input $x_n=x_*$, as we show next. 


\subsection{Linearisation and Mori--Zwanzig memory kernel}
\label{sec:lin}
Assume a constant input signal $x(t)\equiv x_*$ and let $(h_*,c_*)$ be an equilibrium of~\eqref{eq:limiting-ode_skip_c}--\eqref{eq:limiting-ode_skip_h}. Since $a_j>0$ for all $j=1,\dots,m$, the condition $\dot h=0$ in~\eqref{eq:limiting-ode_skip_h} implies $c_*=0$. This in turn implies $q(h_*,x_*)=0$, i.e.\ $\tilde{C}(h_*,x_*)=W_{\tilde{c}}x_*+U_{\tilde{c}}h_*+b_{\tilde{c}}=0$. The equilibrium is therefore unique if $U_{\tilde{c}}$ is invertible and given by $h_*=-U_{\tilde{c}}^{-1}(W_{\tilde{c}}x_*+b_{\tilde{c}})$. Remarkably, the equilibrium $(h_*,c_*)$  does not depend on the forget, input and output gates. If $U_{\tilde{c}}$ is singular there is either no equilibrium or a continuum of equilibria. Linearising around the equilibrium solution by introducing deviations $\eta=h-h_*$ and $\xi=c$, we obtain at first order,
\begin{align}
\dot\eta=A\xi,\qquad \dot\xi=B\eta-\Lambda\xi,
\label{eq:lin}
\end{align}
where
\begin{align}
A&=\diag(a(h_*,x_*)), \nonumber \\
\Lambda&=\diag(e^{-F(h_*,x_*)}), \nonumber \\
B&=\diag(e^{I(h_*,x_*)})U_{\tilde{c}}.
\label{eq:linear-matrices}
\end{align}

For $m=1$ the eigenvalues $\mu$ of~\eqref{eq:lin} satisfy $\mu^2+\lambda^*\mu-a^*e^{I^*}U_{\tilde{c}}=0$, with $a^*=a(h_*,x_*)$, $\lambda^*=\lambda(h_*,x_*)$ and $I^*=I(h_*,x_*)$, so that the equilibrium is stable if and only if $U_{\tilde{c}}<0$. For general $m$ the equilibrium is asymptotically stable if $U_{\tilde{c}}$ is symmetric and negative definite. Indeed, then
\begin{equation*}
E(\eta,\xi)=\tfrac12\,\xi^\top \diag\big(e^{-I(h_*,x_*)}\big)A\,\xi-\tfrac12\,\eta^\top U_{\tilde{c}}\,\eta
\end{equation*}
is a Lyapunov function, since along solutions of~\eqref{eq:lin}
\begin{equation*}
\dot E=-\xi^\top\diag\big(e^{-I(h_*,x_*)}\big)A\Lambda\,\xi\le0.
\end{equation*}
Asymptotic stability then follows from LaSalle's invariance principle. 

This linear setting is the simplest situation in which to motivate the Mori-Zwanzig reduction~\cite{Zwanzig,GottwaldEtAl17}: Employing variation of constants in the second equation of \eqref{eq:lin} yields
\begin{align}
\xi(t)=e^{-\Lambda t}\xi_0+\int_0^t e^{-\Lambda(t-s)}B\eta(s)\,ds,
\end{align}
with initial condition $\xi(0)=\xi_0$. Substituting into the evolution equation for $\eta$ then yields
\begin{align}
\dot\eta(t)=Ae^{-\Lambda t}\xi_0 +\int_0^t K(t-s)\eta(s)\,ds
\label{eq:gle}
\end{align}
with memory kernel
\begin{align}
K(t)&=Ae^{-\Lambda t}B = e^{-\Lambda t}M
\label{eq:gleK}
\end{align}
with
\begin{align}
M&=AB=\diag\big(a^*\odot e^{I^*}\big)\,U_{\tilde{c}},\nonumber
\end{align}
where we used that the diagonal matrices $A$ and $e^{-\Lambda t}$ commute. Thus the resulting memory kernel is a finite sum of real exponential relaxation modes with $K(t)=\sum_{j=1}^m e^{-\lambda_j^*t}\,e_je_j^\top M$, with rank-one matrix-valued coefficients, where $e_j$ denotes the $j$th unit vector. Componentwise, the kernel reads
\begin{align}
K_{ij}(t) = M_{ij}\,e^{-\lambda_i^*t} = a_i^*e^{I_i^*}(U_{\tilde{c}})_{ij}\, e^{-\lambda_i^*t}.
\label{eq:Kij}
\end{align}
Hence every row of the memory kernel involves just a single exponential relaxation rate $\lambda_i^*$ (recall that $\lambda_j^*=\lambda_j(h_*,x_*)>0$ for all $j=1,\dots,m$). This is caused by the rather strong architectural restriction of the LSTM, in which each hidden variable is driven only by its own cell state, cf.~\eqref{eq:limiting-ode_skip_h}. Although there are $m$ possible relaxation rates in the complete kernel, each hidden-state component receives its history through a single exponential timescale, with coefficients coupling it to all the other hidden variables. Moreover, the exponential memory decay follows explicitly from the forget-gate structure rather than through specific projection operators defining the resolved subspace~\cite{VenturiLi23}. 
Moreover, the kernel satisfies $\dot K=-\Lambda K$, which allows one to convert~\eqref{eq:gle} back into the second-order form $\ddot\eta+\Lambda\dot\eta=M\eta$, the linearisation of~\eqref{eq:second-order}: a system of linearly coupled, damped second-order equations with friction coefficients $\lambda_i^*$.

The linear equation~\eqref{eq:gle} is of the same type as a generalised Langevin equation with a resolved drift (that is in this simple case zero), a memory term, and a forcing term due to the unresolved initial state~\cite{Zwanzig,GivonEtAl04}. More precisely, \eqref{eq:gle} is exactly the Mori--Zwanzig equation for the linear system~\eqref{eq:lin} with the finite-rank projection $(\mathcal P f)(\eta,\xi)=f(\eta,0)$, which sets the unresolved variables to zero~\cite{Zwanzig,GottwaldEtAl17,ChorinEtAl00,ChorinEtAl02}: the Markovian term vanishes, the memory kernel is $K(t)$, and the noise term is $Ae^{-\Lambda t}\xi_0$, where the initial conditions $\xi_0$ of the unresolved variables are viewed as random variables. Unlike in the classical generalised Langevin equation, here this forcing is a deterministic transient that decays exponentially, and no fluctuation--dissipation relation links it to the kernel. A statistical Mori--Zwanzig projection defined by conditional expectation with respect to a measure under which $\eta$ and $\xi$ are correlated would, however, in general lead to a nonzero Markovian term and a different kernel.


\subsection{Memory kernels representable by residual LSTMs}
\label{sec:kernels}
The structure of~\eqref{eq:gleK} answers, in the linear regime, the question of which memory kernels a residual LSTM can represent. Since $b_f$, $b_{\tilde{c}}$ and $U_{\tilde{c}}$ are unrestricted, $\Lambda$ can be any positive diagonal matrix and $M$ any invertible $m\times m$ matrix, so that the representable kernels are of the form
\begin{align}
\mathcal K_m=\big\{&K(t)=e^{-\Lambda t}M\colon\ \Lambda=\diag(\lambda_1,\dots,\lambda_m),\nonumber\\
&\lambda_i>0,\ M\in\R^{m\times m}\ \text{invertible}\big\}.
\label{eq:kernel-class}
\end{align}
Each hidden variable thus has its own memory time, set by its forget gate, and the entire memory is carried by $m$ exponential modes. The restriction to a single timescale per row is the signature of a Markovian embedding with one auxiliary variable per hidden unit. This is the reverse of the familiar construction in which a generalised Langevin equation with an exponential-sum kernel is embedded into a finite-dimensional Markovian system~\cite{Kupferman04,CeriottiEtAl09,Pavliotis14}.

Richer kernels arise for projected observables. The output $y=W_yh+b_y$ with $d_y<m$ is a projection of the $2m$-dimensional Markovian state $(\eta,\xi)$. Eliminating the remaining $2m-d_y$ directions from~\eqref{eq:lin} via variation of constants yields a memory kernel for $y$ with up to $2m-d_y$ exponential modes, which are typically complex-valued. Similarly, an architectural variant in which each hidden variable reads out $p>m$ cells through a matrix $W_{hc}\in\R^{m\times p}$, $\dot h=a\odot(W_{hc}\tanh(c))$, would yield $K(t)=AW_{hc}e^{-\Lambda t}B$, with $\Lambda\in\R^{p\times p}$ and $B\in\R^{p\times m}$, and hence $p$ exponential modes in every row; such kernels can approximate completely monotone kernels, for example power laws, on finite time windows. In all these cases, however, the memory is that of a projected observable of a finite-dimensional Markovian system, and the kernels are finite sums of exponentials. Intrinsically infinite-dimensional memory, such as a power-law or delay kernel, can only be approximated, at a cost that grows with the required memory span; for linear recurrent networks this has been termed the curse of memory~\cite{LiEtAl21,LiEtAl22}.


\section{Numerical illustration}
\label{sec:num}

We consider here LSTMs in the context of learning a chaotic dynamical system from (possibly partial) observations. Once trained on a time series with sampling time $\dt$ the LSTM forms a surrogate map that is run autoregressively to produce future states, separated in time by the same sampling time $\dt$. In autoregressive forecasting the output is fed back as the next input, $x_n=y_n=W_y h_n + b_y$, and the network becomes a discretisation of the autonomous system
\begin{align}
\dot c&=-\lambda(h, W_y h + b_y)\odot c+q(h, W_y h + b_y), \nonumber\\
\dot h&=a(h, W_y h + b_y)\odot\tanh(c).
\label{eq:closed-loop}
\end{align}
We remark that the proof of Theorem~\ref{thm:limit} carries over to this case, since $h$, and hence the input $W_yh+b_y$, remains bounded on finite time intervals. 

The continuum limit suggests a practical consequence for networks trained on data, which we will test here. The sampling interval enters the network only through the bias scaling~\eqref{eq:bias} and the residual step~\eqref{eq:hn_skip}. A network trained on data sampled at $\dt_1$ can therefore be deployed at a different sampling interval $\dt_2\neq\dt_1$, without retraining, by replacing $\dt_1$ by $\dt_2$ in these two places; the network then discretises the same system~\eqref{eq:closed-loop} with a different step. This is an instance of transfer learning. Further, a trained network carries memory in its cell states. We will explore in how far this memory is able to resolve the memory of the underlying dynamical system that generated the data. 


\subsection{The models}
\label{sec:model}
We consider the Lorenz system (L63)~\cite{Lorenz63}
\begin{align}
\dot{X}_1 & = \sigma(X_2-X_1), \nonumber\\
\dot{X}_2 & = X_1(\rho-X_3)-X_2, \nonumber\\
\dot{X}_3 & = X_1X_2-\beta X_3,
\label{eq:L63}
\end{align}
with the classical parameters $\sigma=10$, $\rho=28$ and $\beta=8/3$, leading to chaotic dynamics with a maximal Lyapunov exponent of $\lambda_{\max}=0.906$. We write~\eqref{eq:L63} in the compact form $\dot X=F_{63}(X)$ for $X=(X_1,X_2,X_3)^\top$. To illustrate that LSTMs allow for transfer learning across different sampling times as suggested by the continuous-time description, we observe in Section~\ref{sec:transfer-l63} the full state, $x_n=X(t_n)$ with $d=d_y=3$. 

We remark that, by the argument of Section~\ref{sec:lin}, every equilibrium of~\eqref{eq:closed-loop} has $c_*=0$ and solves the linear equation $(U_{\tilde{c}}+W_{\tilde{c}} W_y)h_*=-(W_{\tilde{c}} b_y+b_{\tilde{c}})$. A residual LSTM therefore has at most one isolated equilibrium in closed loop. It cannot reproduce, for example, the three equilibria of the Lorenz system, although, as we show below, it can approximate the dynamics on its attractor.

To test whether a trained network learns the memory of the system that generated the data, we consider the Lorenz system driven by a hidden linear variable,
\begin{align}
\dot X=F_{63}(X)+e_1u,\qquad\dot u=-\gamma(u+X_1),
\label{eq:driven}
\end{align}
with $e_1=(1,0,0)^\top$, but only observe $X$. Eliminating $u$ by variation of constants, as for the cell states in Section~\ref{sec:cntlim}, yields the memory equation
\begin{align}
\dot X={}&F_{63}(X)+e_1\!\int_0^t\!K_{\rm MZ}(t-s)X_1(s)\,ds\nonumber\\
&+e^{-\gamma t}u_0e_1,
\label{eq:driven-mz}
\end{align}
with the kernel $K_{\rm MZ}(\tau)=-\gamma e^{-\gamma\tau}$. As in Section~\ref{sec:lin}, \eqref{eq:driven-mz} is the Mori--Zwanzig equation of~\eqref{eq:driven} for the projection $(\mathcal Pf)(X,u)=f(X,0)$, with the nonlinear Markovian term $F_{63}$. The memory consists of a single exponential mode, generated by a single unresolved variable. This is exactly the kind of memory a cell state provides (cf. \eqref{eq:kernel-class}).

The relaxation rate $\gamma$ decides whether the memory can be resolved in the data for a given sample time $\dt$. For too large values of $\gamma$ the dynamics of $u$ becomes quickly slaved to the L63 dynamics, with $u(t)\approx\bar u(X(t))$. We use $\gamma=5$, for which $u$ is not determined by $X$ (the best polynomial fit $\bar u(X)$ explains only 93\% of the variance of $u$). 

To assess the importance of capturing the inherent memory, we further consider three memoryless closure models for the multiscale system~\eqref{eq:driven}. First, we simply ignore the fast dynamics and set $u=0$ in the evolution for $X$ with $\dot X = F_{63}(X)$. Second, we consider the limiting dynamics for $\gamma\to\infty$ and replace $u$ by $-X_1$, leading to $\dot X=F_{63}(X)-e_1X_1$. Lastly, we replace $u$ in the evolution equation for $X$ by a polynomial $\bar u(X)$ (including all $56$ monomials of degree at most $5$), fitted by least squares to $u$ along the training trajectory.

All trajectories are computed with an adaptive eighth-order Runge--Kutta method with tolerance $10^{-10}$, after discarding a transient of 50 time units to ensure that the dynamics has settled on the attractor. For each system we train on one trajectory of $10^4$ time units and test on an independent trajectory of 2000 time units, which starts from a different initial condition; coarser sampling intervals are obtained by subsampling. Time is always measured in the time units of~\eqref{eq:L63}.


\subsection{Training}
\label{sec:training}
We use residual LSTMs with $m=64$ hidden variables, trained to predict the next observation. We perform an isotropic normalisation of the data $X_n$ according to $X\mapsto(X-\bar X)/\bar\sigma$, where $\bar X$ is the mean of the training data and  $\bar\sigma=8.5$ is the root mean square of the standard deviations of the individual components~\cite{platt2022systematic}. In the following, $x_n$ denotes the transformed observation at time $t_n$. Driven by $x_0,\dots,x_n$, the output $y_{n+1}=W_yh_{n+1}+b_y$ approximates $x_{n+1}$. All weight matrices $W_{y,o,i,f,\tilde{c}}$ and unscaled biases $b_{y,o,i,f,\tilde{c}}$ are trained, whereas the sampling interval enters explicitly through~\eqref{eq:bias} and~\eqref{eq:hn_skip}, measured in units of a reference time $\tau_{\rm ref}=0.1$.

Each training sample is a window $T=[0,T_e]$ of the training trajectory that starts at a time drawn uniformly at random, so that the windows are, to good approximation, independent samples from the attractor. The network starts from the hidden state $h_0=W_y^+(x_0-b_y)$ consistent with the first observation, with the Moore--Penrose pseudo-inverse $W_y^+$, and $c_0=0$. In the first part of the window, $[0,t_s]$, the LSTM is driven by the observations in teacher-forcing mode. During this warm-up period its internal state synchronises with the data. For $t\ge0.5$ we record the one-step errors $y_{n}-x_{n}$ and define the teacher-forcing loss $\mathcal{L}_{t}$ as the mean-square of the errors.  At a switch time $t_s$, drawn uniformly from $[1,5]$ for each window, the network changes from being run in teacher forced mode to being run autoregressively, and the input changes from the observations to the network's own previous output. The network runs autonomously for two time units, i.e. $T_e=t_s+2$ with $3\le T_e\le7$. During the autoregressive simulation the errors $y_n-x_n$ enter the autoregressive prediction loss $\mathcal{L}_{p}$. The loss of a window is the sum of the two mean-squared errors $\mathcal{L}_0 = \mathcal{L}_{t}+\mathcal{L}_{p}$. The inclusion of the autoregressive loss is crucial in ensuring a good VPT for LSTMs; small one-step errors $\mathcal{L}_{t}$ do not ensure that the LSTM accurately predicts the dynamics when run autoregressively, and small errors can get amplified by being constantly feed back through the input. Further, the randomisation of the  switch time is important: networks trained with a fixed switch time $t_s$ adapt to the transient internal state reached after that warm-up, and their forecast skill drops markedly for longer warm-ups.

The continuum limit relies on the asymptotic expansions~\eqref{eq:exact-scaled}--\eqref{eq:exact-scaled-i}, i.e. on  $\lambda_j\dt\ll1$ and $e^{I_j}\dt\ll1$. However, training an LSTM on $\mathcal{L}_0$ will typically lead to weights and biases that violate this asymptotic regime. To control this, we impose a soft constraint by adding the regularizing penalty term
\begin{align}
P=\Big\langle\big[\log(\lambda_j\dt_1/\delta)\big]_+^2+\big[\log(e^{I_j}\dt_1/\delta)\big]_+^2\Big\rangle
\label{eq:penalty}
\end{align}
to the loss, with $[z]_+=\max(z,0)$ and $\delta=0.1$, where the average is over cells, time steps and windows. This defines the total loss
\begin{align}
\mathcal{L} = \mathcal{L}_{t} + \mathcal{L}_{p} + \nu P,
\label{eq:loss}
\end{align}
with hyperparameter $\nu$. In the following we choose $\nu=1$; the effect of $\nu$ is discussed in Section~\ref{sec:transfer-l63}. 

We minimise the average loss over batches of 64 windows with Adam~\cite{KingmaBa15}, using 9000 iterations, a warm-up--cosine learning-rate schedule with peak $3\times10^{-3}$, and gradient clipping. The forget- and input-gate biases are initialised as in the chrono initialisation~\cite{TallecOllivier18} with $b_f=-b_i=\log(\tau_j/\tau_{\rm ref})$, with relaxation times $\tau_j$ drawn log-uniformly between $0.05$ and $1$. Special care has to be taken for the initialisation of $U_{\tilde{c}}$. The residual update~\eqref{eq:hn_skip} for $h_n$ is a pure integrator, and the $m-d_y$ directions of the hidden state that the readout $W_y$ does not see are not constrained by the data. With a randomly initialised $U_{\tilde{c}}$, the hidden state drifts along these directions, with components reaching several hundred within 50 time units, which saturated the gates. We therefore initialise $U_{\tilde{c}}=-I+E$ with a random perturbation $E$ of spectral norm about $0.2$, so that the symmetric part of $U_{\tilde{c}}$ is negative definite and, by Section~\ref{sec:lin}, every hidden direction is linearly stable near equilibrium. For each system, sampling interval $\dt_1$ and value of $\nu$ we train 100 networks, which differ in the random initialisation and in the random choice of the training windows. Realisations for which the optimisation diverged are discarded. 

After training, forecasts start after a teacher-forced warm-up of five time units. We measure the forecasting skill by the valid prediction time (VPT)~\cite{PathakEtAl18,vlachas2020backpropagation}, which is defined as the first time at which the error $\norm{y_n-x_n}_2/\sqrt{d}$ exceeds $0.3$, that is, $0.3\,\bar\sigma$ per component in the original variables. The VPT is recorded in units of the Lyapunov time $1/\lambda_{\max}$ and averaged over 100 forecasts. Forecasts are separated in time by 19 time units along the test trajectory to ensure their approximate independence. We report the mean of this VPT over the networks; its standard error is at most 0.03 Lyapunov times.


\subsection{Transfer learning across sampling intervals}
\label{sec:transfer-l63}
We train networks on the fully observed Lorenz system~\eqref{eq:L63} at each of the sampling intervals $\dt_1\in\{0.00125,0.0025,\dots,0.04\}$ and deploy them at $\dt_2$ from the same set.

\begin{figure*}[tbp]
\centering
\includegraphics[width=\textwidth]{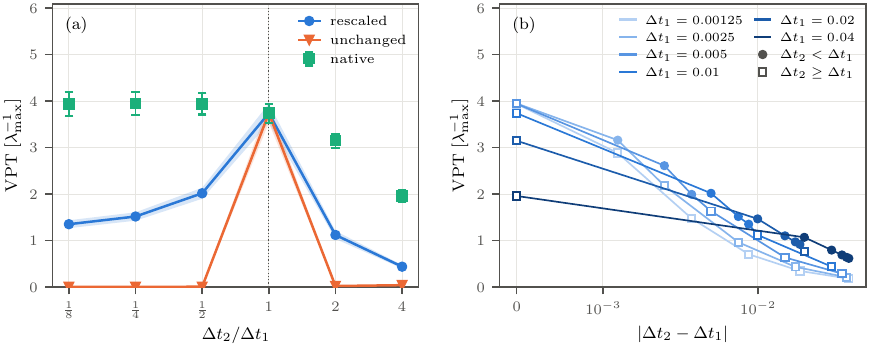}
\caption{Transfer learning across sampling intervals for the Lorenz system~\eqref{eq:L63}. (a) Mean VPT of the networks trained at $\dt_1=0.01$ when deployed at $\dt_2$ with rescaled weights~\eqref{eq:bias} and~\eqref{eq:hn_skip} (circles; band: $\pm$ one standard deviation over the networks) and when reused unchanged (triangles), together with networks trained at $\dt_2$ (squares, mean $\pm$ standard deviation). (b) Mean VPT of the rescaled networks against $|\dt_2-\dt_1|$ for all training intervals. Filled circles: $\dt_2<\dt_1$; open squares: $\dt_2\ge\dt_1$.}
\label{fig:transfer}
\end{figure*}

Figure~\ref{fig:transfer}(a) shows the forecast skill of the networks trained at $\dt_1=0.01$, with ${\rm{VPT}}=3.74$ Lyapunov times when run autoregressively at the same sampling time $\dt_1$. We remark that the forecast skills are in no way comparable to those achieved by much simpler architectures such as random feature maps or reservoir computers~\cite{MaGo25,SchoeWhEtAl26,PathakEtAl18}. If a network, that was trained on data sampled at $\dt_1$, is deployed unchanged at forecast sampling times $\dt_2\neq\dt_1$ the LSTM fails with a VPT of at most $0.04$ for all values of $\dt_2$ considered: the network runs on the wrong clock, advancing its internal time by $\dt_1$ per step while the actual data advance by $\dt_2$. However, when the biases $b_f$ and $b_i$ are rescaled according to~\eqref{eq:bias} and the skip connection in~\eqref{eq:hn_skip} is rescaled, it is clearly seen that the LSTM retains forecast skill, albeit decreasing with increasing mismatch $|\dt_2-\dt_1|$. The skill is ${\rm{VPT}}=2.02$ at $\dt_2=\dt_1/2$ and ${\rm{VPT}}=1.12$ at $\dt_2=2\dt_1$, which is $51\%$ and $36\%$ of the skill of networks trained directly at these intervals. The penalty~\eqref{eq:penalty} is essential for this transfer: without it ($\nu=0$), the forget rates reach $\lambda_j\dt_1\approx33$ along the attractor (99th percentile), and the networks, while slightly more skilful at $\dt_1$ with ${\rm{VPT}}=3.94$, reach only ${\rm{VPT}}=1.07$ at $\dt_2=\dt_1/2$ and ${\rm{VPT}}=0.63$ at $\dt_2=2\dt_1$. With increasing $\nu$ the skill at $\dt_1$ decreases slightly with ${\rm{VPT}}=3.85$, $3.74$ and $3.59$ for $\nu=0.1$, $1$ and $10$, respectively, while the skill at $\dt_2=\dt_1/2$ increases with ${\rm{VPT}}=1.65$, $2.02$ and $2.10$. 

The decrease of skill of the rescaled transfer with $|\dt_2-\dt_1|$ as seen in Fig.~\ref{fig:transfer}(b) can be understood heuristically by employing ideas from backward error analysis~\cite{WarmingHyett74,HairerEtAl06,LeRe04}. The LSTM~\eqref{eq:cn},\eqref{eq:hn_skip} only models the continuous-time system~\eqref{eq:limiting-ode_skip_c}--\eqref{eq:limiting-ode_skip_h} as an Euler discretisation up to $\mathcal{O}(\dt^2)$. Backward error analysis seeks a modified equation which is solved by the discrete LSTM to a higher degree of order. Consider again $z=(c,h)$ and consider an idealised continuous-time LSTM, $\dot z=L(z)$, that reproduces the state of the system that generated the data, whose flow map, expanded in $\dt$, is given by $\varphi_{\dt}(z)=z+\dt L+\tfrac12\dt^2L'L+\mathcal{O}(\dt^3)$. Expanding~\eqref{eq:exact-scaled}--\eqref{eq:exact-scaled-i} to second order shows that one step of the LSTM~\eqref{eq:cn},\eqref{eq:hn_skip} is given by $z_{n+1}=z_n+\dt\,G(z_n)+\dt^2R(z_n)+\mathcal{O}(\dt^3)$, where $G$ is the right-hand side of~\eqref{eq:closed-loop} and $R$ depends on the network parameters but not on $\dt$. Training at $\dt_1$ fits the one-step map to $\varphi_{\dt_1}$, so that $G=L+\dt_1(\tfrac12L'L-R)+\mathcal{O}(\dt_1^2)$. Hence, the learned continuous-time model carries an error of order $\dt_1$. Deployed at $\dt_2$, the network then makes the local error
\begin{align}
z_{n+1}-\varphi_{\dt_2}(z_n)={}&\dt_2(\dt_1-\dt_2)\big(\tfrac12L'L-R\big)(z_n)\nonumber\\
&+\mathcal{O}(\dt^3),
\label{eq:modified}
\end{align}
which corresponds to an error per unit time proportional to $\dt_1-\dt_2$. This error in the state space of the LSTM is then propagated into the state space of the dynamical system linearly via $W_y$. The roughly logarithmic decrease of the VPT with the mismatch $|\dt_2-\dt_1|$ in Fig.~\ref{fig:transfer}(b) is consistent with the sensitivity to initial conditions of chaotic dynamics: an error per unit time proportional to $|\dt_2-\dt_1|$ grows exponentially and reaches the threshold of the VPT after a time that decreases logarithmically with $|\dt_2-\dt_1|$. 

Fig.~\ref{fig:transfer}(b) suggests further practical strategies: one should train at a sampling interval close to the one at which the network is deployed; for example, it is seen that at $\dt_2=0.00125$ the skill is only ${\rm{VPT}}=1.35$ when trained on $\dt_1=0.01$ but ${\rm{VPT}}=1.99$ when trained on $\dt_1=0.005$. Further, at the same ratio $\dt_2/\dt_1$, transfer to a finer interval is more forgiving than transfer to a coarser interval. 

Besides short-time forecasting of individual trajectories,  the rescaled networks are capable of reproducing the long-term statistics of the underlying dynamical system. In five autoregressively run simulations of 500 time units per network, the rescaled networks trained at $\dt_1\le0.01$ reproduced the marginal densities and the autocorrelation function of the attractor in at least 87\% of the runs for all $\dt_2\le0.02$, i.e. up to $\dt_2=16\dt_1$, nearly as often as at $\dt_2=\dt_1$ (93\%--97\%), and in 61\%--89\% of the runs at $\dt_2=0.04$. We consider a run as reproducing the attractor if the mean Wasserstein distance of its marginals from those of the test trajectory is below $0.3\,\bar\sigma$ and if the root-mean-square error of the autocorrelation function of $X_1$ at lags up to $1.5$ time units is below $0.1$. We remark that short-term skill does not guarantee long-term fidelity. For example, the networks trained at $\dt_1=0.02$ have reasonable forecast skill with ${\rm{VPT}}=3.15$ Lyapunov times, but only 8\% of their autoregressive runs at $\dt_2=\dt_1$ reproduce the attractor, and for $\dt_1=0.04$ none do. Note that networks deployed unchanged for $\dt_2\neq\dt_1$ can reproduce the marginal densities, which are invariant under a rescaling of time, but not the temporal correlations: the root-mean-square error of the run-averaged autocorrelation function of $X_1$ at lags up to $1.5$ time units is $0.16$--$0.63$ for the networks trained at $\dt_1=0.005$, against at most $0.08$ after rescaling.


\subsection{Learned memory in a partially observed system}
\label{sec:driven}
We now train networks on the observations $X$ of the driven system~\eqref{eq:driven} with $\gamma=5$, at $\dt_1\in\{0.005,0.01,0.02\}$, and run them autoregressively at their training interval. For these sampling times the forecast skill ranges from ${\rm{VPT}}\approx 3.2$ to ${\rm{VPT}}\approx 3.8$ Lyapunov times (see Table~\ref{tab:memory}). The LSTMs forecast $2.6$ to $3.1$ times longer than the best of the memoryless closure models described in Section~\ref{sec:model}. 

\begin{figure*}[tbp]
\centering
\includegraphics[width=\textwidth]{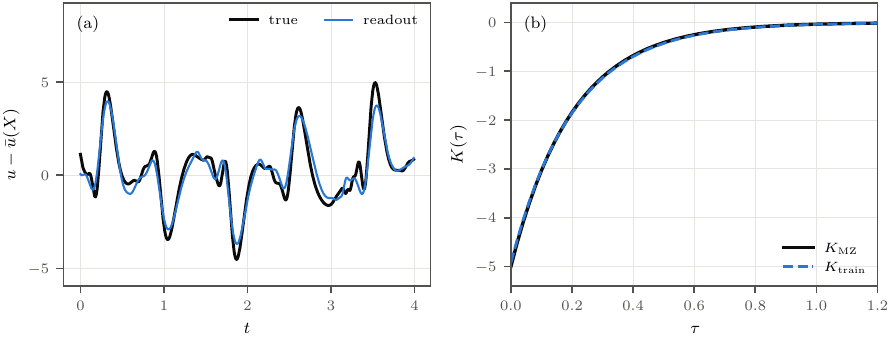}
\caption{Learned memory for the driven Lorenz system~\eqref{eq:driven} with $\gamma=5$, observed through $X$ only. (a) Non-Markovian part $u-\bar u(X)$ of the unobserved variable on test data, and its reconstruction by an affine linear readout of the network state $(c,h)$ for one of the networks trained at $\dt_1=0.01$ ($R^2=0.91$). (b) Memory kernel $K_{\rm MZ}(\tau)=-5e^{-5\tau}$ of~\eqref{eq:driven-mz} and learned kernel $K_{\rm train}(\tau)=b\,e^{a\tau}$ obtained via the fit~\eqref{eq:fit} along autoregressively runs of the LSTMs trained at $\dt_1=0.01$, with the mean values of $a$ and $b$ (Table~\ref{tab:memory}); the shaded band shows the pointwise 5\%--95\% range of the kernels of these networks.}
\label{fig:memory}
\end{figure*}

We first reconstruct the unobserved dynamics $u(t)$ from the LSTM by a linear fit $\hat u=w^\top(c,h,1)^\top$ from the network state to $u$ using least squares. We fit along a teacher-forced run of 150 time units on the test trajectory, and then evaluate the fit on the subsequent 150 time units. The linear fit $\hat u$ reconstructs $u$ with a coefficient of determination $R^2\ge0.998$. We further perform a linear fit of the form $w^\top(c,h,1)^\top$ to the non-Markovian part $u-\bar u(X)$, that cannot be expressed as a function of $X$; this fit reconstructs it with mean values $R^2=0.85$--$0.94$ for the three sampling intervals (here the part ${\bar{u}}(X)$ explainable by the resolved variables $X$ is determined as a polynomial fit of degree 5; cf. Section~\ref{sec:model}). The linear fit is dominated by the cell states, which alone give $R^2=0.78$--$0.88$. We provide a comparison of the non-Markovian part between a test trajectory and the linear fit  in Fig.~\ref{fig:memory}(a).  

The readout $\hat u$ further allows us to directly compare the memory dynamics. We run each network autonomously for 300 time units from 50 initial conditions on the test trajectory, each reached after a teacher-forced warm-up of five time units, generating its own trajectories $\hat X$, and fit
\begin{align}
\frac{d\hat u}{dt}=a\,\hat u+b\,\hat X_1+\text{const}
\label{eq:fit}
\end{align}
to the readout $\hat u$ along these runs, using central differences. For the true system $a=b=-\gamma=-5$. Ignoring transients and a constant, solutions of~\eqref{eq:fit} can be written as $\hat u(t)=\int_0^t\hat K(t-s)\hat X_1(s)\,ds$ with a learned kernel $\hat K(\tau)=b\,e^{a\tau}$. Along runs that reproduce the attractor, the fits explain on average 95\% to 98\% of the variance of $d\hat u/dt$. For $\dt_1\le0.01$, 98\% to 100\% of the runs reproduce the attractor in the sense of Section~\ref{sec:transfer-l63}, and Table~\ref{tab:memory} averages over these runs; for $\dt_1=0.02$ only 13\% do (see below), and the table averages over all runs. The values of $a$ and $b$ are well approximated for a range of different sampling times $\dt_1$. Fig.~\ref{fig:memory}(b) shows the implied memory kernel $K_{\rm{train}}=b\,e^{a\tau}$ and compares with the true dynamical memory kernel $K_{\rm MZ}(\tau)=-5e^{-5\tau}$ of~\eqref{eq:driven-mz}. 

\begin{table}[tbp]
\caption{Learned memory for the driven Lorenz system~\eqref{eq:driven} with $\gamma=5$, for different sampling times $\dt_1$. Recorded are the VPT and the coefficients $(a,b)$ of the fit~\eqref{eq:fit} along autoregressively run trained LSTMs, as mean $\pm$ standard error over 100 networks. The true values are given by $a=b=-\gamma=-5$.}
\label{tab:memory}
\begin{ruledtabular}
\begin{tabular}{lccc}
$\dt_1$ & VPT & $a$ & $b$\\
\hline
0.005 & $3.83\pm0.02$ & $-4.940\pm0.007$ & $-4.937\pm0.005$\\
0.01 & $3.67\pm0.02$ & $-4.891\pm0.011$ & $-4.920\pm0.008$\\
0.02 & $3.16\pm0.02$ & $-4.537\pm0.065$ & $-4.699\pm0.056$\\
\end{tabular}
\end{ruledtabular}
\end{table}

The memory is not carried by a single cell with forget rate $\gamma$. The reconstruction of $u-\bar u(X)$ involves several cells: none contributes more than 12\%, and half of the memory is determined by 10 to 18 cells, whose mean forget rates are spread around $\gamma$, typically between 3 and 9 for $\dt_1=0.01$. Along the attractor the gates, and hence the rates $\lambda_j(h,x)$, vary in time, and the cells are coupled through $h$, so that the learned memory mode is a collectively generated. This is consistent with Section~\ref{sec:kernels}: the memory kernel of a projected observable has modes that differ from the individual forget rates.



\section{Discussion}
\label{sec:disc}

We have derived continuous-time descriptions for LSTMs, providing a concise dynamical systems interpretation of LSTMs. The continuum limit is taken in physical time, as the sampling interval of an input signal that is continuous in time tends to zero. This differs from continuum limits in which network depth plays the role of time~\cite{HaberRuthotto17,E17,HeEtAl16,ChenEtAl18}. We considered here a standard LSTM as well as a modified LSTM that introduces a skip connection for the hidden state, scaled with the sampling time step of the input signal. In the latter case we derived a non-Markovian evolution equation with memory for the hidden variables by eliminating the cell states, and showed that it is equivalent to a second-order, inertial system for the hidden state. Upon linearisation around an equilibrium for a constant input signal, we showed that the memory term can be expressed as a convolution with an exponentially decaying, matrix-valued kernel, as commonly encountered in Mori--Zwanzig reductions, with a single relaxation rate per hidden variable set by its forget gate. Experiments with networks trained on chaotic Lorenz dynamics showed that the continuous-time limit reveals practical consequences, for transfer learning across sampling intervals and for the interpretation of the learned memory.

We remark that the Mori--Zwanzig formalism has previously been used to motivate the application of LSTMs (without skip connections) to reduced-order modelling~\cite{MaEtAl19,MaulikEtAl20}. Similarly, LSTMs have been successfully used to model the memory term in Mori--Zwanzig-type non-Markovian reduced models~\cite{WangEtAl20}. Here, instead, we followed the reverse direction and derived a memory equation from the continuous-time limit of a modified LSTM.

The continuum limit identifies the unscaled biases as the parameters that carry physical timescales. As a consequence, a residual LSTM trained at one sampling interval can be deployed at another, and on irregularly sampled data~\cite{DeBrouwerEtAl19,LechnerHasani20}, by rescaling its gate biases and residual step, provided its gates remain in the asymptotic range $\lambda_j\dt,\,e^{I_j}\dt\ll1$. The skill of such transfer decreases with $|\dt_2-\dt_1|$, because the learned continuous-time model inherits an error of order $\dt_1$ from the first-order discretisation; training on several sampling intervals simultaneously, or a higher-order residual update, may reduce this transfer error. For a partially observed chaotic system with an exponential Mori--Zwanzig kernel, trained networks reconstructed the unobserved variable from their cell states and, on the attractor, reproduced its memory dynamics with a relaxation rate within 3\% of the true one on average for $\dt_1\le0.01$. This memory is, however, distributed over many cells rather than carried by a single forget gate. A meaningful comparison further requires that the memory is not reducible to a function of the observed variables, as it is near a slow manifold, and that its timescale lies within the asymptotic range. Establishing general conditions under which learned and Mori--Zwanzig kernels agree remains an interesting direction for future research. Several further directions remain open. Linearising around time-dependent solutions yields non-convolution kernels $K(t,s)$, which retain the structure that there is a single relaxation rate per row, together with a nonzero Markovian term. We remark that the restriction to one timescale per hidden variable can be lifted by architectural variants such as the one discussed in Section~\ref{sec:kernels}. Finally, it would be interesting to relate the exponential input weight $e^{I}$ in~\eqref{eq:def_lq}, which emerges naturally in the continuum limit, to the exponential gating of the recently proposed xLSTM~\cite{BeckEtAl24}.  


\begin{acknowledgments}
GAG used the AI assistant Claude (Claude Opus 5.5, Anthropic) and ChatGPT (GPT-6.2 Sol). GAG conceived the study, developed the theory, directed the work, reviewed and edited all AI-generated material, and takes full responsibility for the content of this paper. The programming and the numerical experiments in Section~\ref{sec:num} were done with AI as well as Figure~\ref{fig:LSTM}. 

GAG acknowledges support from the Australian Research Council, Grant No. DP260101536.
\end{acknowledgments}

\bibliography{LSTM}

\appendix


\section{Continuum-limit theorem}
\label{a.cntlimthrm}
\begin{theorem}[First-order continuum limit]\label{thm:limit}
Let $x\in C^1([0,T];\R^d)$. Assume all weight matrices and all unscaled biases are fixed, i.e.\ independent of $\dt$. Initialise $h_0,c_0\in\R^m$ independently of $\dt$, use the gate scaling \eqref{eq:bias}, and update the residual LSTM by \eqref{eq:cn} and \eqref{eq:hn_skip}. Then the system of non-autonomous ODEs~\eqref{eq:limiting-ode_skip_c}--\eqref{eq:limiting-ode_skip_h} has a unique solution $(h(t),c(t))$ on $[0,T]$ with $(h(0),c(0))=(h_0,c_0)$. For any fixed finite-dimensional norm there exists $C_T<\infty$, independent of $N$, such that
\begin{align}\label{eq:error}
 \max_{0\le n\le N}\Big(\norm{h_n-h(t_n)}+\norm{c_n-c(t_n)}\Big)
 \le C_T\dt.
\end{align}
The piecewise-linear interpolants converge uniformly on $[0,T]$ with the same $\mathcal{O}(\dt)$ rate.
\end{theorem}

\begin{proof}
Throughout, $C$ denotes a generic constant independent of $n$ and $N$. Write $r=e^{I}$ and $\tilde{c}_n=\tanh \tilde{C}(h_n,x_n)$, and suppress the dependence of $\lambda$, $q$, $r$ and $a$ on $(h_n,x_n)$.

\emph{A priori bounds.} Since $0<o_{n,j}<1$, every component satisfies $|h_{n+1,j}-h_{n,j}|<\dt$, hence $\norm{h_n}_\infty\le\norm{h_0}_\infty+T$. Since $x$ is continuous on $[0,T]$ and $h_n$ is bounded, $r_j(h_n,x_n)\le M_T$ for a constant $M_T$ independent of $n$ and $N$. Since $0<f_{n,j}<1$, $0<i_{n,j}\le\dt M_T$ by~\eqref{eq:exact-scaled-i}, and $|\tilde{c}_{n,j}|\le1$,
\begin{align}\label{eq:bound}
 \norm{c_n}_\infty\le\norm{c_0}_\infty+TM_T.
\end{align}
The same bounds hold for solutions of~\eqref{eq:limiting-ode_skip_c}--\eqref{eq:limiting-ode_skip_h}: since $0<a_j<1$, we have $|\dot h_j|<1$, and since the cell equation~\eqref{eq:limiting-ode_skip_c} is linear in $c$ with positive decay rates $\lambda_j$, componentwise variation of constants with $|q_j|\le r_j\le M_T$ along the bounded $h$-trajectory gives $\norm{c(t)}_\infty\le\norm{c_0}_\infty+tM_T$. The smoothness of the vector field guarantees the existence and uniqueness of solutions of~\eqref{eq:limiting-ode_skip_c}--\eqref{eq:limiting-ode_skip_h} on $[0,T]$. Let $\mathcal B$ denote a compact set containing the discrete and the continuous trajectories.

\emph{Consistency.} By~\eqref{eq:exact-scaled}--\eqref{eq:exact-scaled-i}, the cell increment is
\begin{align}
\frac{c_{n+1}-c_n}{\dt} &=-\frac{\lambda}{\bm1+\dt\lambda}\odot c_n +\frac{r}{\bm1+\dt r}\odot \tilde{c}_n \nonumber\\
&=-\lambda\odot c_n+q+\mathcal{O}(\dt),
\label{eq:cell-exact}
\end{align}
uniformly on $\mathcal B$. In particular $c_{n+1}-c_n=\mathcal{O}(\dt)$, and because $\tanh$ is globally 1-Lipschitz,
\begin{align}
 \frac{h_{n+1}-h_n}{\dt}
 =a(h_n,x_n)\odot\tanh(c_n)+\mathcal{O}(\dt).
\end{align}
Thus the discrete update is a forward-Euler step for~\eqref{eq:limiting-ode_skip_c}--\eqref{eq:limiting-ode_skip_h} up to $\mathcal{O}(\dt^2)$ corrections.

\emph{Convergence.} Let $\zeta=(h,c)$ and let $\mathcal F(\zeta,t)$ denote the right-hand side of~\eqref{eq:limiting-ode_skip_c}--\eqref{eq:limiting-ode_skip_h}. On $\mathcal B$, $\mathcal F$ is uniformly Lipschitz in $\zeta$ with some constant $L$ and, because $x\in C^1$, Lipschitz in $t$; hence the exact solution has a Lipschitz continuous derivative and an Euler local defect of $\mathcal{O}(\dt^2)$. Defining the discretisation error $e_n=\zeta_n-\zeta(t_n)$ with $\zeta_n=(h_n,c_n)$, we therefore obtain
\begin{align}
 \norm{e_{n+1}}\le(1+L\dt)\norm{e_n}+C\dt^2.
\end{align}
Since $e_0=0$, the discrete Gr\"onwall inequality implies $\max_n\norm{e_n}\le C_T\dt$ with $C_T=C(e^{LT}-1)/L$. The bounded derivatives of the ODE solution and the bounded discrete increments extend the same estimate to piecewise-linear interpolation.
\end{proof}

\begin{remark}[Output-gate scaling]\label{rem:output}
One may instead retain the literal skip update $h_{n+1}=h_n+o_n\odot\tanh(c_{n+1})$ and choose $b_o^{(\dt)}=b_o+\log(\dt)\bm1$. Then $o_n=\dt\, e^{O(h_n,x_n)}+\mathcal{O}(\dt^2)$, and the limiting hidden-state equation becomes $\dot h=e^{O(h,x)}\odot\tanh(c)$. This is not equivalent to~\eqref{eq:limiting-ode_skip_h}: the bound $|\dot h_j|<1$, on which the a priori estimates in the proof of Theorem~\ref{thm:limit} rely, is lost, and solutions may blow up in finite time. For example, for $m=1$, $O(h,x)=2h$ and for gate pre-activations $F$, $I$, $\tilde C$ that are independent of $h$ such that $\lambda=q=1$, the initial condition $(h_0,c_0)=(0,1)$ gives $c(t)\equiv1$ and $\dot h=\tanh(1)\,e^{2h}$, whose solution blows up at $t^*=1/(2\tanh 1)\approx0.66$. Convergence then only holds on compact subintervals of the maximal interval of existence. The explicit factor $\dt$ in~\eqref{eq:hn_skip} preserves a conventional sigmoid output gate and guarantees global existence of the limit.
\end{remark}

\begin{remark}[Standard LSTM]\label{rem:standard}
For the standard LSTM~\eqref{eq:hn_standard}, \eqref{eq:cn} with the bias scaling~\eqref{eq:bias}, assume $\norm{U_o}_\infty<4$. Then $G(h;c,x)=\sigma(O(h,x))\odot\tanh(c)$ is a contraction in $h$ with constant $\kappa=\norm{U_o}_\infty/4<1$, uniformly in $(c,x)$, and its unique fixed point $h=H(c,x)$ is Lipschitz continuous by the uniform contraction principle. The cell state satisfies the bound~\eqref{eq:bound}, and $c_{n+1}-c_n=\mathcal{O}(\dt)$ and $x_{n+1}-x_n=\mathcal{O}(\dt)$. Hence the distance $d_n=\norm{h_n-H(c_n,x_n)}_\infty$ from the slow manifold satisfies $d_{n+1}\le\kappa d_n+C\dt$, so that $d_n\le\kappa^nd_0+C\dt/(1-\kappa)$. For a consistently initialised hidden state, $h_0=H(c_0,x_0)$, the cell update is therefore a forward-Euler step for~\eqref{eq:limiting-ode_standard_c} with $h=H(c,x)$ up to $\mathcal{O}(\dt^2)$ corrections, and the argument in the proof of Theorem~\ref{thm:limit} yields first-order convergence to~\eqref{eq:limiting-ode_standard_c}--\eqref{eq:limiting-ode_standard_h}. For general $h_0$, the cell state still converges at first order, since $\sum_n\dt\,\kappa^n d_0=\mathcal{O}(\dt)$, and the hidden state does so after an initial layer of $\mathcal{O}(\log(1/\dt))$ time steps.
\end{remark}


\end{document}